\documentclass[conference,letterpaper,10pt]{IEEEtran}

\usepackage[T1]{fontenc}
\usepackage{comment, graphicx, xcolor, booktabs, algorithm, algpseudocode, xspace, listings, multirow, enumitem, tikz, siunitx, amsmath, amsthm, xtab}
\usepackage{array}
\usepackage{threeparttable}
\usepackage{soul}
\usepackage{bbding} 
\usepackage{pifont}
\usepackage{pbox}
\usepackage{capt-of}
\usepackage[many]{tcolorbox}
\newtcolorbox[auto counter]{mybox}[2][]{enhanced jigsaw,  breakable, #1}

\graphicspath{{figure/}}

\usepackage[backend=biber, style=ieee, sorting=none, natbib=true]{biblatex}
\usepackage[hidelinks]{hyperref}
\hypersetup{
  pdftitle={Hopper++: LLM-driven Hybrid Library Fuzzing},
  pdfauthor={Hanyu Wang, Yunlong Lyu, Peng Chen, Hao Chen},
  pdfsubject={DSN 2027 Regular paper submission},
  pdfkeywords={Fuzzing, Vulnerability Detection, Automated Test Generation}
}

\newcommand{\tool}{\textsc{Hopper++}\xspace}

\lstdefinelanguage{Hopper}{
  sensitive = true,
  keywords={call, load, update, assert, file},
  morekeywords=[2]={mut*, const*},
  comment=[l]{//},
  morestring=[b]',
  morestring=[b]"
}

\title{\tool: LLM-guided Hybrid Library Fuzzing}
\author{%
  \IEEEauthorblockN{Hanyu Wang\IEEEauthorrefmark{1}, Yunlong Lyu\IEEEauthorrefmark{1},
    Peng Chen\IEEEauthorrefmark{2}, and Hao Chen\IEEEauthorrefmark{1}}
  \IEEEauthorblockA{%
    \IEEEauthorrefmark{1}The University of Hong Kong \qquad
    \IEEEauthorrefmark{2}Independent Researcher\\
    \href{mailto:wanghanyu2634@connect.hku.hk}{wanghanyu2634@connect.hku.hk} \quad
    \href{mailto:yunlong.lyu97@gmail.com}{yunlong.lyu97@gmail.com} \quad
    \href{mailto:spinpx@gmail.com}{spinpx@gmail.com} \quad
    \href{mailto:chenho@hku.hk}{chenho@hku.hk}}
}

\begin{document}

\maketitle
% DSN requires a nonempty abstract of at most 150 words.
\begin{abstract}

Library fuzzing requires exploring API call sequences and argument values that jointly determine which library behaviors a test can reach. Hopper enables automated exploration of this space by encoding API interactions as domain-specific language (DSL) programs and executing them through an interpreter. Runtime coverage feedback guides the exploration, but vast search spaces make it inefficient. Recent work on harness generation shows that large language models (LLMs) can use API semantic knowledge to construct meaningful call sequences. To take advantage of LLMs, we propose hybrid library fuzzing, which combines interpretative, coverage-guided exploration with continuous LLM guidance, and implement it in Hopper++. Hopper++ uses coverage feedback to target underexplored APIs and effective examples to guide DSL generation. Across 17 libraries, Hopper++ achieves an 81.59\% branch coverage gain over Hopper in 24-hour fuzzing campaigns and reports 10 new bugs, nine confirmed by upstream developers.

\end{abstract}


\section{Introduction}
\label{sec:intro}

% 1. background: importance of library security
Modern software systems depend on reusable libraries for tasks such as image processing (e.g. libpng~\cite{libpng}), compression (e.g. zlib~\cite{zlib}), parsing (e.g. cJSON~\cite{cjson}), and data storage (e.g. SQLite~\cite{sqlite3}). A defect in a widely used library can affect many applications built upon it. Testing library code is therefore an important part of improving software security. Fuzzing helps discover such defects by executing software with large numbers of generated inputs and monitoring the resulting behavior. In library fuzzing, generated inputs reach library code through API calls, allowing fuzzers to test components reused by many applications. For example, OSS-Fuzz reported that, as of May 2025, it had helped identify and fix more than 13,000 vulnerabilities and 50,000 bugs across 1,000 open-source projects~\cite{ossfuzz}.

% 2. library fuzzing and its challenges
Library fuzzing tests a library by invoking its APIs with generated arguments and sequences of calls. A fuzz driver connects the fuzzer to these APIs and prepares the inputs and program state required for each invocation. Producing effective drivers can be challenging because an API call may depend on both its arguments and the state created by earlier calls~\cite{hopper2023,green2022graphfuzz}. For example, a call may require a handle created by an earlier call and a length argument consistent with the supplied buffer. Call ordering and argument selection must therefore be considered together. Without consideration of constraints on those two dimensions, invalid API and argument combinations consume executions without reaching deeper library code.
Therefore, writing effective fuzz drivers typically requires both detailed knowledge of the library and extensive manual efforts in early years~\cite{oss-fuzz-guide}.

% 3. prior art on library fuzzing
Recent work has explored ways to automate library fuzzing.
One line of research uses static analysis to infer API usage from existing consumer programs~\cite{babic2019fudge,ispoglou2020fuzzgen}. They can generate fuzz drivers that reflect the usage patterns of existing programs, but they may not explore the full space of possible API interactions.
Another line of research explore API interactions with a user-provided API schema~\cite{green2022graphfuzz}. They eliminate the requirement of consumer programs in generating fuzz drivers, but they require users to provide a schema that describes the relationships between APIs.
To generate meaningful API usage effectively, LLM-based approaches have been proposed to leverage semantic knowledge of LLMs to generate fuzz drivers directly~\cite{promptfuzz, ccs_25_promefuzz}. They generate prompts for guiding LLMs to generate fuzz drivers and execute them, using coverage feedback to guide the next round of generation. However, they are blocked by slow LLM invocation and only implicitly infer knowledge of API constraints learned during execution, which can lead to inefficient fuzzing and overwhelming false positives.
Compared with the above work, Hopper~\cite{hopper2023} represents API calls as DSL programs executed by an interpreter, using grammar-aware mutation and runtime feedback to explore call sequences and learn API constraints.
It provides a grey-box library fuzzing framework that supports fast, interpretative execution of API interactions, making explicit the whole search space in libraries.

%To generate meaningful API usages efficiently, prior library fuzzers draw on different sources of guidance. FuzzGen~\cite{fuzzgen2020} derives fuzz drivers through whole-system analysis, while GraphFuzz~\cite{graphfuzz2022} uses lifetime-aware dataflow graphs and a user-provided API schema. PromptFuzz~\cite{promptfuzz} combines LLM-generated programs with coverage-guided prompt mutation to construct fuzz drivers. Hopper~\cite{hopper2023} represents API calls as DSL programs executed by an interpreter, using grammar-aware mutation and runtime feedback to explore call sequences and learn API constraints.

% 4. reasons of choosing Hopper and its limitations
The core bottleneck in library fuzzing lies in the exploration of API call sequences and argument values that jointly determine which library behaviors a test can reach. Hopper addresses this challenge by representing candidate API usages as DSL programs and executing them with a reusable interpreter. It uses coverage feedback to evolve these programs and runtime feedback to learn API constraints, enabling broad exploration of API usages without writing a separate driver for each API~\cite{hopper2023}. We build on Hopper because it provides a framework for this joint search, while its explicit DSL programs allow semantic information to guide which API usages are explored and how the programs are constructed. Yet the space of possible programs remains vast, and finding useful API combinations through execution alone can still require many trials. Three related problems remain in this workflow. First, generating effective DSL programs requires both valid API usage and semantic API interactions to accelerate the exploration of underexplored APIs. Second, API requirements learned during fuzzing must be infered and verified explicitly so that later tests do not repeat invalid calls. Third, reported crashes must be distinguished from API misuse so that manual review can focus on genuine library defects.

% 5. Hopper++
To address these challenges, we introduce hybrid library fuzzing, which combines LLM-based guidance on API usage with interpretative, coverage-guided exploration. Semantic guidance shapes candidate DSL programs, execution reveals the library behavior they reach, and coverage feedback steers subsequent exploration. We implement this approach in Hopper++, an extension of Hopper that applies semantic guidance to program generation, constraint handling, and failure analysis. For DSL generation, Hopper++ uses two complementary forms of guidance. Previously effective programs show the LLM how to structure API interactions, while source-level coverage helps select which APIs to explore next. Generated programs are executed and the resulting seeds and coverage information update the guidance used in later rounds. For constraint handling, Hopper++ initializes API requirements from library headers before fuzzing and updates them as execution reveals new requirements. When Hopper's rule-based analysis of a crash or timeout yields no actionable constraint, online inference examines the failing program and runtime diagnostics to propose constraints for subsequent tests. These constraints are reconciled with existing rules before use. After the fuzzing campaign, a separate offline validation stage reproduces crashes and examines API-usage evidence to select candidate library bugs for manual review. Together, these components use semantic information to guide API exploration during fuzzing and focus subsequent review on the most plausible bug reports.

% 6. results
Our experiments show that Hopper++ improves library exploration while making the resulting crashes easier to investigate. Across 17 libraries, Hopper++ covers more branches than Hopper on 16 in 24-hour fuzzing campaigns, with a median relative improvement of 81.59\%. Beyond this coverage gain, Hopper++ discovers 10 new library bugs, 9 of which have been confirmed by upstream developers. Its crash validation module reduces the number of reports requiring manual review from 2,663 to 128 (95.19\%) while retaining all 43 crash instances judged valid in this evaluation, helping researchers focus on crashes more likely to reveal genuine library defects. Together, these results show that Hopper++ combines semantic guidance with coverage-guided DSL search to broaden library exploration and uses execution evidence to focus crash review on plausible library bugs.
\section{Background}

\subsection{Library Fuzzing}

Library fuzzing seeks to discover defects by executing diverse interactions with a library's public APIs. Each test combines an API call sequence with argument values, including objects or resources produced by earlier calls. The resulting library behavior depends on both these choices and the state established along the way. Effective testing therefore requires exploring how APIs are used together as well as the values supplied to individual calls.

\noindent\textbf{Role of the fuzz driver.} A fuzz driver acts as the library's caller, translating generated inputs into API arguments and managing the state and resources needed to invoke them~\cite{ispoglou2020fuzzgen,green2022graphfuzz}. \autoref{lst:zlib-driver} illustrates this role with zlib decompression~\cite{zlib_manual}. The fuzzer provides a byte array and its length to \texttt{LLVMFuzzerTestOneInput}. The driver initializes a stream, supplies input and output buffers, calls \texttt{inflate} once, and releases the stream. Here, the fuzzer varies the input bytes and their length, while the driver determines the call sequence and output-buffer capacity. 

\begin{lstlisting}[
  language=C,
  float=t,
  basicstyle=\ttfamily\footnotesize,
  columns=fullflexible,
  keepspaces=true,
  breaklines=true,
  breakatwhitespace=true,
  keywordstyle=\bfseries,
  commentstyle=\itshape,
  stringstyle=\ttfamily,
  numbers=left,
  numberstyle=\scriptsize\color{black!55},
  numbersep=5pt,
  numberblanklines=false,
  xleftmargin=1.6em,
  xrightmargin=0.3em,
  frame=tb,
  rulecolor=\color{black!35},
  framerule=0.35pt,
  framesep=4pt,
  captionpos=b,
  abovecaptionskip=7pt,
  belowcaptionskip=2pt,
  caption={A minimal zlib decompression fuzz driver.},
  label={lst:zlib-driver}
]
#include <limits.h>
#include <stddef.h>
#include <stdint.h>
#define ZLIB_CONST
#include <zlib.h>

int LLVMFuzzerTestOneInput(const uint8_t *data,
                           size_t size) {
    if (size > UINT_MAX) return 0;

    z_stream s = {0};
    if (inflateInit(&s) != Z_OK) return 0;

    unsigned char out[4096];
    s.next_in = data;
    s.avail_in = (uInt)size;
    s.next_out = out;
    s.avail_out = sizeof(out);
    (void)inflate(&s, Z_NO_FLUSH);
    (void)inflateEnd(&s);
    return 0;
}
\end{lstlisting}

\noindent\textbf{Semantic dependencies.} Argument types alone do not capture all requirements for using an API. In the example, \texttt{inflate} requires an initialized stream, and \texttt{avail\_in} must describe the bytes available at \texttt{next\_in}. The first requirement connects calls through object state, and the second connects a buffer with its length. These dependencies couple sequence construction with argument generation because changing an earlier call can change which objects and values are suitable for a later call. Satisfying the calling requirements still allows the fuzzer to supply malformed compressed data and exercise the library's data-validation and error-handling paths~\cite{zlib_manual}.

\noindent\textbf{Exploration scope and difficulty.} A driver's logic determines which API interactions its inputs can express. Drivers may use input-dependent branches and loops to vary calls, but the example in \autoref{lst:zlib-driver} exposes a fixed sequence. No mutation of its input bytes can add \texttt{inflateReset} and reuse the stream for another input. Exploring such interactions requires varying both the calls and their arguments. As more calls and parameter choices are considered, the number of possible combinations grows, and each combination must be evaluated in the state established by its preceding calls. Combinations that violate API requirements may terminate early or fail because of misuse. Effective library fuzzing must therefore explore diverse interactions while constructing the calling contexts needed to reach meaningful library behavior.

\begin{figure}
  \centering 
  \includegraphics[width=1\linewidth]{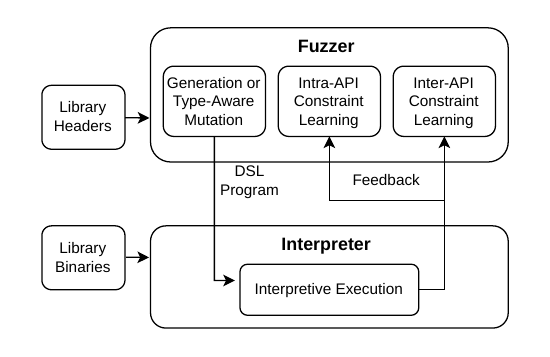}
  \caption{Main components of Hopper~\cite{hopper2023}.}
  \label{fig:Hopper}
\end{figure}

\subsection{Interpretative Fuzzing with Hopper}
Interpretative fuzzing explores this search space by treating API usage as a mutable input to an interpreter. The fuzzer generates descriptions of API calls and their dependencies, and the interpreter executes them against the target library. Hopper implements this approach using DSL programs as its test inputs~\cite{hopper2023}. Each program specifies API calls, typed arguments, and references to values produced by earlier calls. As shown in \autoref{fig:Hopper}, Hopper's grammar-aware fuzzer generates these programs, while an interpreter linked with the target library executes their calls in order.

Hopper initializes exploration by constructing DSL programs from library API signatures. The interpreter executes them against the instrumented library, and the fuzzer retains programs that reach new branches as seeds. Hopper then uses grammar-aware mutation to change calls and typed arguments in those seeds while preserving DSL syntax. Runtime feedback also helps it learn intra- and inter-API constraints that guide later mutations. This cycle of execution, coverage-based seed retention, and constrained mutation explores new API usages without compiling a driver for each sequence~\cite{hopper2023}.

\subsection{Challenges}
Hopper's feedback loop gives three tasks to the fuzzer: generating DSL programs that reach new library behavior, learning API constraints so that later programs avoid invalid calls, and recording the programs that trigger failures. However, a large program search space and limited semantic information leave a distinct difficulty in each one. We discuss these challenges in the order of the fuzzing workflow, from DSL generation through reusable API constraints to crash review.

\begin{figure*}
  \centering
  \includegraphics[width=\textwidth]{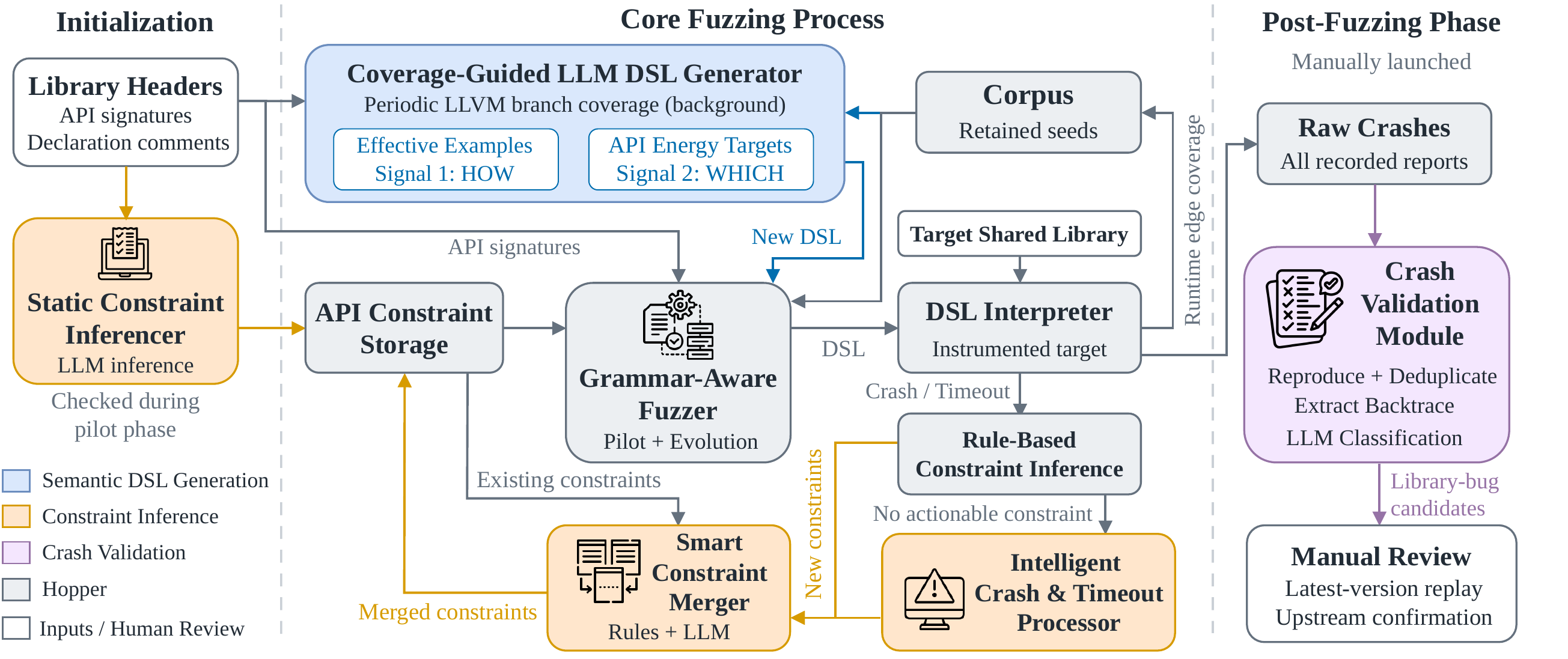}
  \caption{The overall architecture design of Hopper++.}
  \label{fig:design_overview}
\end{figure*}

\noindent\textbf{Semantic DSL generation.}
Hopper generates DSL programs from API signatures and evolves them through grammar-aware mutation, which preserves syntactic validity~\cite{hopper2023}. Its learned constraints further prevent some invalid calls, such as passing an unacceptable value to a particular argument. Effective exploration, however, requires more than well-formed programs that satisfy known constraints. The fuzzer must decide \emph{how} to combine calls, object state, and arguments into a meaningful interaction, for example by creating and initializing a handle before passing it to a dependent call with a consistent buffer length. It must also decide \emph{which} APIs to explore next, rather than repeatedly exercising behavior that is already covered. Coverage feedback indicates which programs to retain only after they have been executed, and it says little about which untried combinations are likely to succeed. As a result, the fuzzer spends many executions on programs that are invalid, terminate on shallow paths, or repeat existing behavior. Hopper++ addresses this challenge with LLM-based DSL generation guided by two complementary signals: previously effective programs show the model how to construct valid API interactions, while source-level coverage information determines which underexplored APIs to target.

\noindent\textbf{API constraint inference and reconciliation.}
Unlike individual programs, API constraints are reusable rules that can be applied to every later test case calling the same API. Hopper learns intra- and inter-API constraints from runtime feedback, deriving them from new coverage and from crashes that match its predefined failure patterns~\cite{hopper2023}. Learning constraints through execution alone has two limitations. First, a constraint can only be discovered after test cases violate it, which may take many failed trials. And even if there are supposed to be constraints for this API, crashes that do not match the predefined pattern will not be able to reveal it. Second, constraints obtained from different sources and at different stages may target the same API argument, so each new constraint must be reconciled with existing ones rather than simply appended, which could otherwise introduce redundancy or contradictions. If constraints are discovered late or applied inconsistently, later test cases may repeat invalid calls that earlier executions have already exposed. Hopper++ therefore flexibly updated API constraints throughout the campaign. It infers initial constraints from library headers before fuzzing, invokes LLM-based inference during fuzzing when rule-based crash and timeout analysis yields no actionable constraint, and reconciles every new constraint with the stored constraint set before it guides subsequent generation and mutation.

\noindent\textbf{Post-fuzzing crash validation.}
Hopper records the programs that trigger crashes, which preserves each failure point for later investigation. A crash alone, however, does not imply that the library is defective~\cite{promptfuzz,lessons2026}. Because the fuzzer synthesizes the calling program itself, a crash may result from invalid API usage in the generated program, such as a NULL argument that the API does not accept or a buffer length that does not match the supplied buffer. Signals and sanitizer reports show where execution failed but not whether the calling program respected the API's contract. Researchers must therefore inspect crash reports manually to separate plausible library defects from API misuse, and this effort grows with the number of reports a campaign produces. Hopper++ addresses this challenge with an offline crash validation stage after fuzzing. It reproduces each crash and examines evidence about API usage to select candidate library bugs for human review. Final confirmation remains with the analyst and the upstream developers.

%These challenges motivate the three groups of mechanisms in Hopper++, which Section~\ref{sec:design} presents in the same order.
\section{Design}
\label{sec:design}

\subsection{Overview}

Hopper++ retains Hopper's interpreter and coverage-guided mutation loop as its execution backbone~\cite{hopper2023}. It adds semantic awareness to the DSL programs and inferred API constraints guide subsequent generation and mutation. After fuzzing, offline validation module screens crash reports to select candidates for manual review. \autoref{fig:design_overview} shows these three functional groups and their connections to Hopper.

To guide the joint search over API call sequences and arguments, Hopper++ couples LLM-based synthesis with continuous coverage-guided mutation. It derives generation guidance from execution feedback at both the program and API levels. Programs that have increased coverage provide concrete examples of API interactions, while per-API coverage and exploration history guide the choice of subsequent targets. Together, these signals connect the LLM's program construction with the current progress of fuzzing. Generated programs use Hopper's DSL, allowing candidates that increase coverage to become seeds for further mutation of both calls and arguments. New seeds and their coverage update the examples and API targets for subsequent generation, so execution evidence continuously informs semantic synthesis. LLM generation runs in the background while fuzzing continues. This hybrid loop aims to reduce invalid and repetitive exploration by combining semantically informed proposals, execution-based selection, and sustained mutation of useful programs.

Hopper++ also maintains API constraints throughout the campaign. Before fuzzing, it infers initial constraints from library headers. During fuzzing, when rule-based analysis of a crash or timeout yields no actionable constraint, LLM-based analysis can infer additional constraints. Hopper++ reconciles new constraints with those already stored and uses the resulting record to guide subsequent program generation and mutation. 

After the fuzzing campaign, Hopper++ processes recorded crashes offline. It reproduces reports, extracts evidence about each failure and its API usage, and classifies reports to identify plausible library defects. The resulting candidates and supporting evidence are forwarded for manual review.

\subsection{Coverage-Guided LLM DSL Generation}
\begin{figure}
\centering 
\includegraphics[width=1\linewidth]{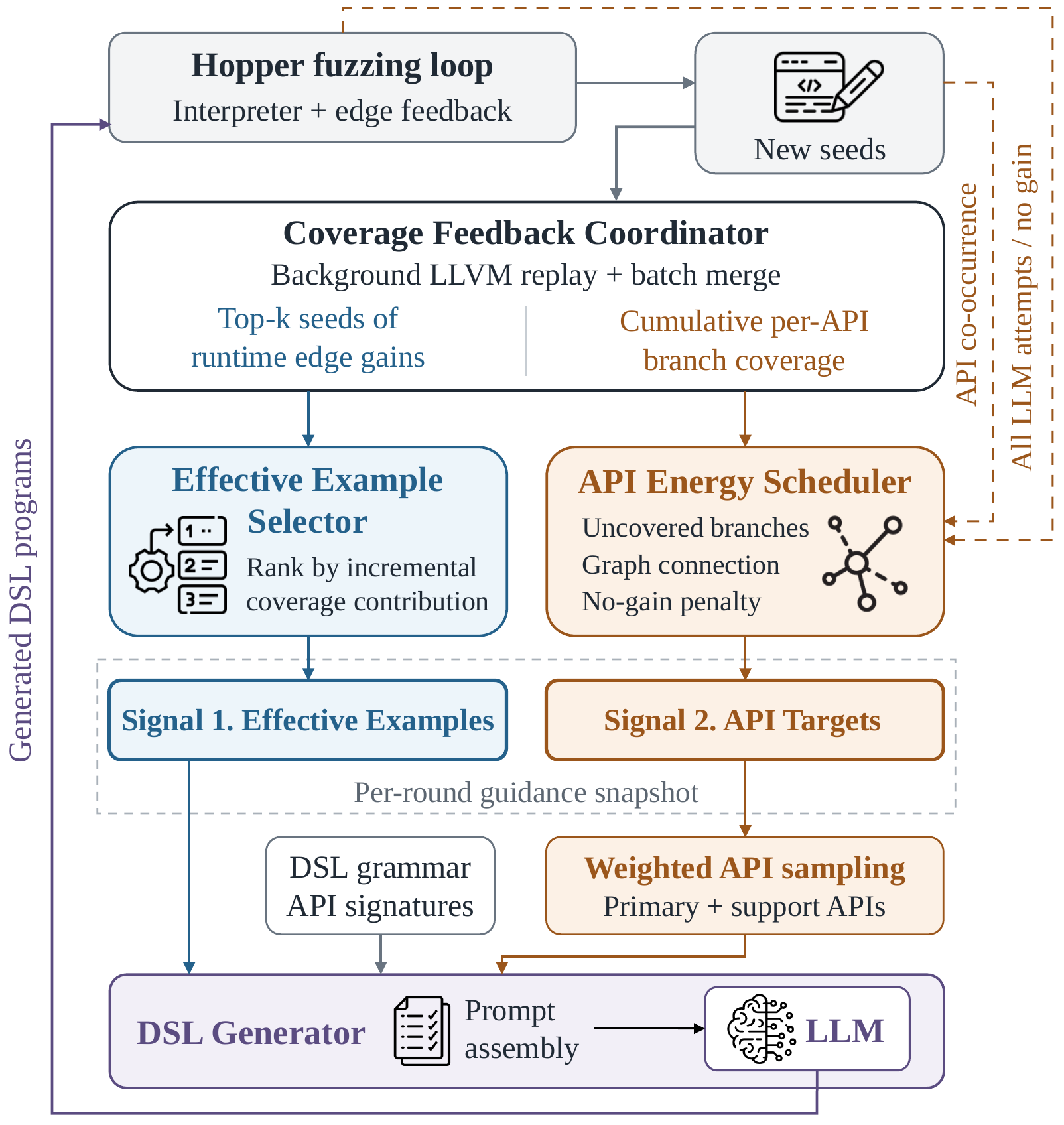}
\caption{Coverage-guided LLM DSL generation workflow.}
\label{fig:dsl_generation}
\end{figure}

Hopper++ uses execution feedback to select program examples and API targets that jointly guide LLM-based DSL generation. As shown in \autoref{fig:dsl_generation}, it periodically replays newly retained seeds to measure program-level coverage contributions and update cumulative API coverage. It selects programs with observed coverage gains as examples for constructing API interactions. To choose where to explore next, it uses API coverage and exploration history to assign generation priorities. For each generation request, it samples target APIs according to these priorities and combines them with the selected examples in a prompt specifying the DSL and library interface. It executes the generated programs through Hopper's interpreter and retains those that increase coverage for continued mutation. Finally, it refreshes the examples during subsequent coverage rounds and updates API priorities using execution outcomes. Through this loop, Hopper++ grounds new program generation in observed API interactions while adapting its exploration targets to the progress of fuzzing.

\subsubsection{Coverage Feedback Coordinator}
Coverage feedback is the critical signal that provides actionable guidance to contribute more effective DSL program generation. 
However, source-level coverage is costly to collect, while the fuzzing loop relies on high execution throughput. Hopper++ therefore uses two tiers of feedback. The hot fuzzing path keeps Hopper's lightweight edge bitmap, while a background coordinator collects LLVM source-based branch coverage~\cite{llvm-cov} periodically (i.e., every five minutes by default). In each round, the coordinator snapshots the seeds discovered since the previous round, replays them under source-level instrumentation, merges the resulting profiles into a cumulative coverage baseline in a single batch, and exports per-function branch coverage. Unlike raw bitmap edges, this source-level coverage can be mapped to individual library APIs, so it yields guidance the LLM can reason about directly.
%To bound the cost of precise attribution, only the top-k seeds ranked by runtime edge gain are separately evaluated against the pre-round baseline. 
The cumulative per-API coverage informs the API energy scheduler, while the separately measured seed contributions inform the effective example selector. Each round ends by atomically collecting a versioned guidance.
%LLM workers always read a complete snapshot, and neither the fuzzing loop nor the generators ever block on coverage collection.

\subsubsection{Effective Example Selector}
The effective example selector supplies complete DSL programs as references for composing API interactions. It uses observed coverage gains to choose these references, allowing the LLM to draw on programs that have already reached new branches.

The selector considers programs that parse successfully and terminate normally during replay. The coordinator uses the cumulative branch coverage recorded at the end of the previous collection round as a common baseline. A candidate's incremental coverage contribution counts the branches it reaches beyond this baseline. Candidates must meet a minimum gain requirement and are ranked by this contribution to form a bounded example set. The selected programs enter the prompt as references for constructing interactions involving the current target APIs.

\subsubsection{API Target Selector}
\begin{figure}[t]
    \centering
    \includegraphics[width=\columnwidth,trim={20bp 3bp 2bp 8bp},clip]{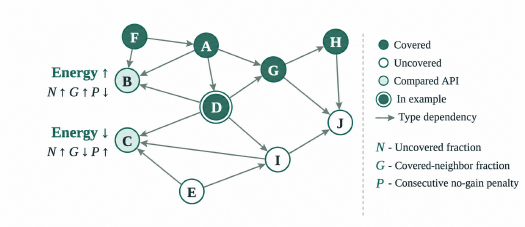}
    \caption{Illustrative parameter-type dependency graph for extending an example that calls D, marked by a double outline. The relative energy comparison assumes equal positive weights and uncovered fractions, with fewer consecutive no-gain attempts for B.}
    \label{fig:api-energy}
\end{figure}

Given an example DSL program, the API target selector uses coverage feedback and API parameter-type dependencies to choose APIs for extending its interactions. A directed edge in the dependency graph connects an API that produces a type to an API that accepts that type as a parameter. In \autoref{fig:api-energy}, the example calls D, whose output type connects it to candidate extensions B and C. The selector assigns priorities to candidate APIs using the following three factors.

\noindent\textbf{Remaining coverage.} For a candidate API $a$, let $B_{\mathrm{covered}}(a)$ and $B_{\mathrm{total}}(a)$ denote its cumulative covered branch count and total measurable branch count. The uncovered fraction $N(a)=1-B_{\mathrm{covered}}(a)/B_{\mathrm{total}}(a)$ gives higher priority to APIs with more remaining coverage relative to their size.

\noindent\textbf{Type-dependency context.} The graph score $G(a)$ is the fraction of $a$'s type-dependency neighbors that have at least one covered branch in the cumulative coverage profile. It favors candidates connected to APIs already explored by the fuzzer. In the figure, all three neighbors of B have covered branches, giving $G(B)=1$, whereas only D among C's three neighbors has covered branches, giving $G(C)=1/3$.

\noindent\textbf{Consecutive attempts without gain.} Let $n_a$ count consecutive generation attempts targeting $a$ that produce no new coverage. An attempt targeting $a$ that increases coverage resets $n_a$ to zero. The penalty $P(a)=n_a/(n_a+k)$ grows with this count, where $k>0$ controls the growth rate and $P(a)=1/2$ when $n_a=k$. The illustrated comparison assumes $n_B<n_C$, so $P(B)<P(C)$.

The scheduler combines these three terms, each in $[0,1]$, into a nonnegative generation priority, or energy:
\begin{equation}
E(a)=\max\{0,\;w_{nc}N(a)+w_gG(a)-w_pP(a)\},
\end{equation}
where the nonnegative weights $w_{nc}$, $w_g$, and $w_p$ control the relative influence of the three factors. The coverage and graph terms raise priority, while the penalty lowers it. The outer maximum clips negative values to zero. The figure uses equal positive weights and uncovered fractions for illustration. Under these conditions, B's higher graph score and lower penalty give it higher energy than C.

For each draw, let $\mathcal{A}$ denote the current set of candidate APIs. The probability of selecting $a$ is
\begin{equation}
\Pr(a) = \frac{(E(a)+\epsilon)^{\tau}}{\sum_{b\in\mathcal{A}}(E(b)+\epsilon)^{\tau}},
\end{equation}
where $\epsilon>0$ gives every candidate a positive selection probability, including those with zero priority. The exponent $\tau>0$ controls the preference for higher priorities, with larger values concentrating selection more strongly. Sampling multiple targets proceeds without replacement, so an API already selected for the request is removed from $\mathcal{A}$ before the next draw. The sampled APIs become targets for subsequent DSL synthesis.

\subsubsection{DSL Program Synthesis}
For each request, the generator samples one primary API and a small number of secondary APIs without replacement, and attaches the prerequisite APIs (e.g., constructors and setup routines) linked to them in the co-occurrence graph. This lifecycle-aware bundling addresses a common failure of LLM-generated harnesses for libraries: calls that are semantically invalid because their required object context is missing. The prompt is then assembled from (1) precise DSL grammar instructions; (2) the selected effective examples, explicitly labeled as structural guidance only; (3) the sampled API targets with compact coverage summaries, energy components, and support APIs, together with an instruction to focus on the primary target; and (4) the target library's header file, which supplies the API signatures. The generated DSL programs are submitted to Hopper's interpreter. Programs that increase coverage are retained in the corpus for subsequent mutation, and the updated corpus informs the next guidance round.

\subsection{API Constraint Inference and Reconciliation}

Hopper++ maintains API constraints as shared guidance for program generation and mutation. Static inference from library headers initializes these constraints before fuzzing, while analysis of crashes and timeouts can add constraints revealed during execution. Since constraints from different sources may overlap or conflict, Hopper++ reconciles new requirements with the stored constraint set before applying them to subsequent tests.

\subsubsection{Static Constraint Inference}
Hopper's runtime constraint inference depends on the executions observed during fuzzing and the patterns covered by its inference rules. A semantic requirement may remain undiscovered if no test exposes it or if the resulting feedback does not match an inference rule. Missing requirements can lead to API misuse and crashes that are mistaken for library defects. Hopper++ supplements runtime inference by deriving semantic constraints from library interfaces before fuzzing, making these requirements available without waiting for the corresponding execution feedback.

Hopper++ provides the LLM with API declarations and associated documentation from library headers. It also specifies the supported constraint types and which are permitted for each parameter type. The LLM interprets the API descriptions and expresses the inferred usage requirements as structured constraints on specific API arguments. Hopper++ checks the response format and converts accepted constraints into the fuzzer's internal representation. It then tests these constraints during the pilot phase and removes those found to be problematic. The resulting constraint set guides subsequent program generation and mutation.

\subsubsection{Inference from Crashes and Timeouts}
During fuzzing, Hopper first applies rule-based analysis to crashes and timeouts to infer API constraints. When this analysis yields no actionable constraint, Hopper++ invokes LLM-based inference to examine the unresolved event. For each such event, the module receives four categories of input: (1) the crash signal or timeout status, (2) available sanitizer output, (3) the DSL program that triggered the event, and (4) the constraints currently applied to functions in that program.

The LLM returns a proposed explanation of the failure and any inferred API constraints. Hopper++ passes the proposed constraints to the reconciliation stage, where they are considered alongside stored constraints. The resulting constraint set guides subsequent DSL generation and mutation. Crash reports remain available for offline review whether or not online analysis yields an actionable constraint.

\subsubsection{Constraint Reconciliation}
Constraints inferred at different stages may overlap or conflict with requirements already stored for the same API argument. Hopper++ reconciles these requirements before updating the constraint record used by subsequent tests. It applies deterministic merge rules to straightforward cases and uses the LLM for cases requiring semantic interpretation, including initialization and type-conversion requirements.

For these semantic cases, Hopper++ presents the existing and newly inferred constraints together to the LLM. It asks the model to compare their requirements and decide whether to keep the existing constraint, replace it with the new one, or combine the two. The structured response contains the resulting constraint value and an explanation of the decision. Hopper++ writes the returned value into the constraint store so that the reconciled requirement can guide subsequent program generation and mutation.

\begin{figure}
\centering 
\includegraphics[width=1\linewidth]{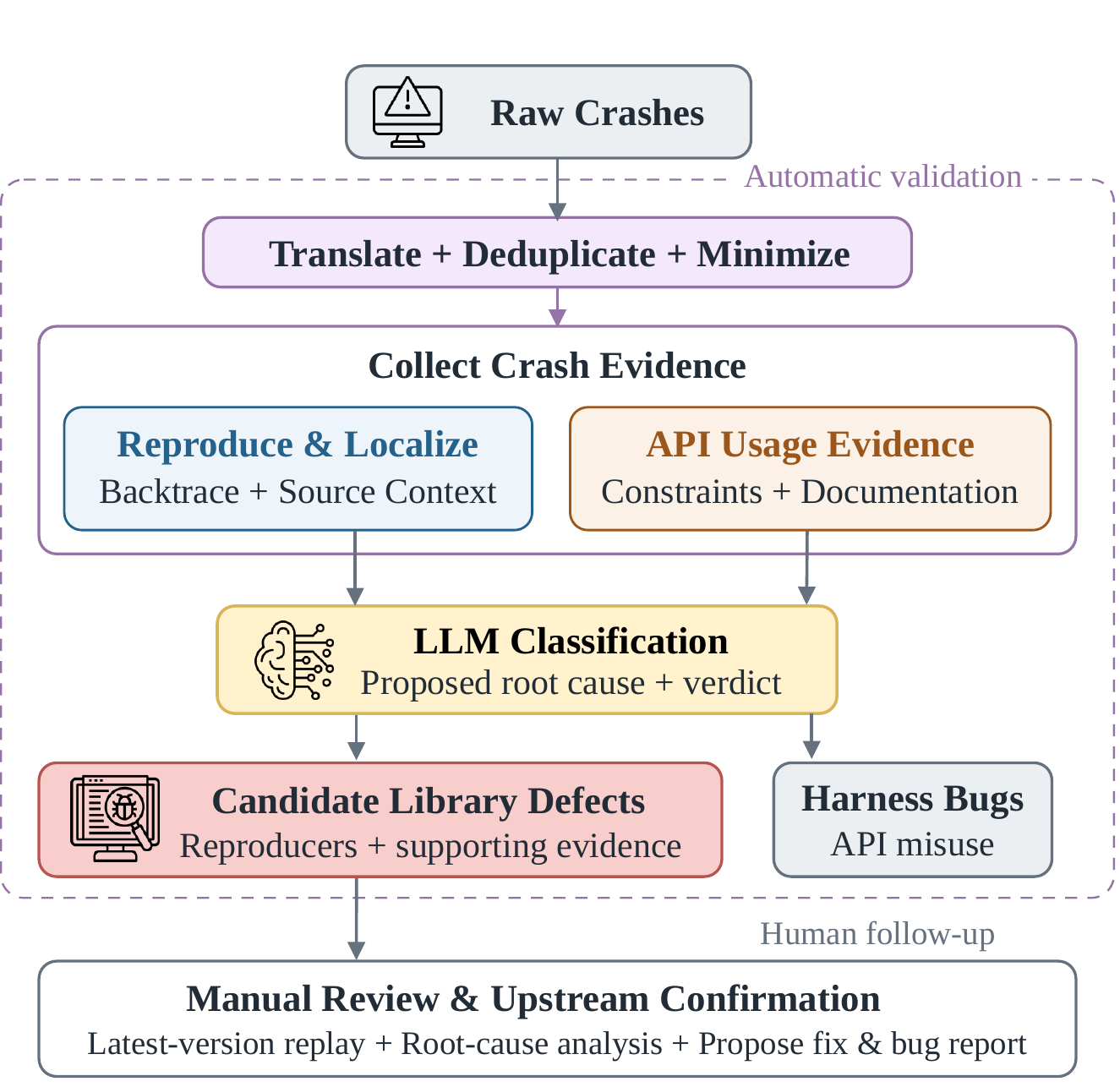}
\caption{Workflow of the crash validation module.}
\label{fig:crash_validation}
\end{figure}

\subsection{Post-Fuzzing Crash Validation}
A crash may result from a library defect or from invalid API usage in a generated program. Because the crash signal alone cannot distinguish these cases, Hopper++ examines crash reports after the fuzzing campaign and selects plausible library-defect candidates for manual review.

As shown in \autoref{fig:crash_validation}, Hopper++ converts crashing DSL programs into C reproducers, then deduplicates and minimizes the reports by crash location and edge coverage. For each remaining report, it reproduces the failure and extracts target-library stack frames and nearby source context. To support classification, it also supplies the LLM with argument provenance, recorded constraint signals, and relevant API documentation. The LLM returns a proposed root cause and classification result. Candidate library defects are then packaged with their reproducers and supporting evidence for manual review.
\section{Implementation}
\label{sec:implementation}

We implement Hopper++ in Rust as an extension of Hopper~\cite{hopper2023}. LLM requests are sent through an
OpenAI-compatible API. This section describes three implementation aspects that the design depends on: keeping LLM latency off the fuzzing path, extracting API information for static constraint inference, and extracting the evidence used in crash validation.

\subsection{Decoupling LLM Latency from Fuzzing}

An LLM request takes seconds, while Hopper executes thousands of programs per second. Hopper++ therefore keeps every LLM interaction off the fuzzing hot path. For DSL generation, background producer threads write each
generated program to a uniquely named file in a queue directory. The fuzzing loop periodically consumes this queue during the evolution phase: it parses each file, executes valid programs through Hopper's standard execution path, and deletes the file regardless of the outcome. Parsing
runs inside a panic boundary, so a malformed program produced by the model is discarded without affecting the fuzzer. Online constraint inference follows the same principle. When rule-based analysis yields no actionable constraint, Hopper++ hands the failure context to a background thread that performs a single inference task and then terminates.

Coverage guidance is likewise computed in the background. A coordinator thread replays new seeds and updates the cumulative coverage profile, then publishes each guidance snapshot by writing a temporary file and renaming
it atomically. Generation workers therefore always read either the previous snapshot or the complete new one, never a partially written one. Because an experiment runs many fuzzer instances concurrently, Hopper++ also bounds the number of in-flight LLM requests across all instances with a shared set of file-lock slots. Without this limit, concurrent instances could saturate the model endpoint and cause repeated
timeouts.

\subsection{Static Constraint Extraction}

Static constraint inference starts by recovering API information from the target library's headers. Hopper++ runs the C preprocessor to resolve macros and conditional compilation, and parses the result with tree-sitter~\cite{treesitter} to locate function declarations. For each function, it records the name, return type, parameter list, and preceding documentation comment. It also merges signatures from Hopper's function gadgets, which can include functions that the parsed headers do not declare.

Functions are grouped into batches to fit the model's context window. Each prompt contains the serialized signatures and comments, the supported constraint types with their semantics, the constraint types permitted for
each parameter type, and a JSON output schema. Hopper++ extracts the JSON object from the response even when the model wraps it in additional text, validates it against the schema, and converts accepted entries into Hopper's internal constraint representation. Inferred constraints are cached per function to avoid repeated LLM calls. Constraints that fail pilot-phase testing are removed from the configuration, and a constraint that refers to a function or argument absent from the gadget table is rejected instead of terminating the campaign.

\subsection{Crash Evidence Extraction}

Crash validation runs as a standalone tool manually invoked after
fuzzing, building on Hopper's existing C translation and crash
deduplication~\cite{hopper2023}. For each deduplicated crash, Hopper++
attempts to obtain a backtrace by executing the translated C reproducer
with AddressSanitizer~\cite{asan2012}, falling back to GDB when no usable
sanitizer backtrace is available~\cite{gdb_backtrace}. If neither
execution produces a usable backtrace, the module uses
constraint-violation annotations or the target call recorded in the DSL
to identify a candidate function for source inspection.

For backtrace-based localization, the module resolves frame locations
against the configured target-library source tree. Bare filenames are
matched through a source-file index, and frames that cannot be resolved
within that tree are discarded. The module retains a bounded number
of frames and extracts line-numbered source windows around their
reported locations within a fixed context budget.

The API-usage evidence is extracted programmatically before LLM
classification. Argument provenance follows DSL load and call
statements, including pointer aliases, to identify whether an
argument originates from a NULL literal, an earlier API call, or a
generated buffer with a declared length. Alias traversal is bounded,
and arguments that cannot be resolved are reported as unresolved.

Constraint signals are extracted separately from inline
\texttt{NonNull} and \texttt{NeedInit} assertions and recorded
constraint-violation annotations. Documentation lookup searches the
library headers and then implementation sources for the relevant
function. It accepts a documentation comment only when that comment
immediately precedes the corresponding declaration or definition in
the parse tree. If no matching comment is found, the documentation
field is omitted. The extracted provenance, constraint signals, and
available documentation are supplied alongside reproduction and
localization evidence to support the LLM's classification.
\section{Evaluation}

We evaluate Hopper++ at two levels. We first compare its final branch coverage with Hopper under the same fuzzing budget and report the library bugs discovered. Then, we examine the coverage reached by LLM-generated programs within Hopper++ runs, the correctness of statically inferred API constraints, and the filtering effect achieved by post-fuzzing crash validation module. These analyses characterize the observed behavior of the mechanisms without attributing the system's overall gains to any single component.

\subsection{Experimental Setup}
We evaluate Hopper++ on 17 libraries spanning structured-data parsing (cJSON and libxml2), file identification (libmagic), networking and security (c-ares, libpcap, libssh, and OpenSSL), image and color processing (lcms, libpng, and libjpeg-turbo), multimedia codecs (libaom, libvpx, and libopus), text processing (HarfBuzz and RE2), compression (zlib), and embedded databases (SQLite). \autoref{tab:branch-coverage} lists their versions, lines of code, tested APIs and instrumented branch counts.

We use the original Hopper as our primary baseline. For each library, all compared configurations use the same library revision, build configuration, instrumentation, and computing resources. Each configuration runs for 24 hours per library and is repeated in five independent trials. Hopper++ uses GLM-5.3~\cite{glm53_2026} for its LLM calls. Unless otherwise stated, we report the arithmetic mean across the five trials.

\subsection{System-Level Fuzzing Effectiveness}

\begin{table}[t]
\centering
\caption{Target library characteristics and branch coverage after 24 hours. Gains are calculated from unrounded means.}
\label{tab:branch-coverage}
\setlength{\tabcolsep}{2pt}
\resizebox{\columnwidth}{!}{%
\begin{tabular}{@{}llrrrrr>{\bfseries}r>{\bfseries}r@{}}
\toprule
Library & Revision & LOC & APIs & Branches
        & Hopper & Hopper++ & $\Delta$ & Gain (\%) \\
\midrule
c-ares        & 5b181482 & 39,991  & 138 & 10,324  & 3,983 & 6,155  & +2,172 & +54.54  \\
cJSON         & fb16e5cf & 3,512   & 78  & 1,060   & 819   & 951    & +132   & +16.08  \\
HarfBuzz      & 46644f88 & 137,205 & 534 & 20,150  & 4,396 & 10,399 & +6,003 & +136.56 \\
lcms          & 8db7d032 & 41,757  & 296 & 9,668   & 1,857 & 1,776  & -81    & -4.37   \\
libaom        & a40ed1ea & 225,218 & 38  & 52,250  & 1,120 & 2,247  & +1,127 & +100.65 \\
libjpeg-turbo & 1157d37c & 71,983  & 78  & 17,066  & 2,469 & 4,483  & +2,014 & +81.59  \\
libmagic      & 5e57b94c & 20,636  & 19  & 7,840   & 1,979 & 3,736  & +1,757 & +88.82  \\
libopus       & 228a0f85 & 55,877  & 87  & 10,654  & 5,332 & 7,547  & +2,215 & +41.55  \\
libpcap       & 8d6fce21 & 51,414  & 89  & 7,732   & 2,611 & 3,557  & +946   & +36.21  \\
libpng        & d1d0abef & 38,508  & 269 & 7,870   & 1,336 & 2,952  & +1,616 & +120.87 \\
libssh        & 26c59422 & 73,473  & 253 & 17,136  & 2,587 & 3,384  & +797   & +30.83  \\
libvpx        & 5c880e08 & 65,876  & 26  & 8,276   & 2,315 & 3,449  & +1,134 & +48.98  \\
libxml2       & c6324894 & 163,111 & 973 & 58,780  & 6,366 & 15,647 & +9,281 & +145.77 \\
OpenSSL       & 862229aa & 583,239 & 583 & 143,658 & 3,859 & 8,625  & +4,766 & +123.50 \\
RE2           & 972a15ce & 18,992  & 70  & 19,072  & 3,741 & 4,466  & +725   & +19.38  \\
SQLite3       & 2fed9802 & 270,482 & 278 & 41,464  & 3,063 & 6,370  & +3,307 & +107.92 \\
zlib          & e3dc0a85 & 13,309  & 88  & 3,040   & 916   & 2,060  & +1,144 & +124.77 \\
\midrule
\multicolumn{8}{@{}l}{Median relative gain} & \textbf{+81.59} \\
\bottomrule
\end{tabular}%
}
\end{table}

\subsubsection{Branch Coverage}
To assess whether Hopper++ increases final branch coverage under the same 24-hour budget, \autoref{tab:branch-coverage} reports the mean number of branches covered by Hopper and Hopper++ after 24 hours on each of the 17 libraries. For each library, we calculate relative improvement as the difference between the two five-trial means divided by the Hopper mean. The absolute difference gives the net increase in covered branches. We report both because a large percentage gain on a small library may represent only a few additional branches. For example, zlib gains 124.77\% but only 1,143 branches, while c-ares gains 54.54\% yet reaches 2,172 additional branches. A ranking by percentage therefore does not determine the ranking by additional coverage.

Hopper++ covers more branches than Hopper on 16 of the 17 libraries, with a median relative improvement of 81.59\%, and at least doubles mean coverage on seven of them. The largest absolute gains occur in libxml2 (9,281 additional branches), HarfBuzz (6,003), and OpenSSL (4,766), corresponding to relative improvements of 146\%, 137\%, and 123\%, respectively. Even the smallest positive gain, 16.1\% on cJSON, is notable given Hopper's already high baseline coverage: Hopper already covers 77.3\% of its branches, and Hopper++ raises this to 89.7\%, a gain of 12.4 percentage points. The uncovered fraction falls from 22.7\% to 10.3\%, reducing the number of uncovered branches by approximately 55\%.

The only regression is lcms, where Hopper++ covers on average approximately 81 fewer branches (4.4\% lower). Hopper++ covers fewer branches than Hopper in four of the five trials. One possible explanation is that reaching deeper color-management paths requires valid ICC profiles and compatible sequences of profile and transform operations, which additional targeted API calls alone may not provide. We have not verified this hypothesis with execution traces, and the final averages alone do not identify a component-specific cause.

Overall, Hopper++ achieves higher final branch coverage than Hopper on nearly all tested libraries. Because these system-level results do not isolate individual mechanisms, \autoref{sec:mechanisms} examines the coverage reached by LLM-generated programs and the effectiveness of the other mechanisms.

\begin{table*}[t]
\centering
\caption{Verified library bugs discovered by Hopper++.}
\label{tab:library-bugs}
\footnotesize
\setlength{\tabcolsep}{4pt}
\resizebox{\textwidth}{!}{%
\begin{tabular}{@{}rlllllll@{}}
\toprule
ID & Library & Location & Buggy function & Bug type
   & Status \\
\midrule
1 & HarfBuzz & hb-ot-tag.cc:676 
  & \texttt{hb\_ot\_tags\_to\_script\_and\_language} & Null pointer dereference
  & Confirmed \\

2 & HarfBuzz & hb-buffer-serialize.cc:870 
  & \texttt{hb\_buffer\_deserialize\_unicode}
  & Invalid state / abort
  & Confirmed \\

3 & HarfBuzz & hb-buffer-serialize.cc:799 
  & \texttt{hb\_buffer\_deserialize\_glyphs}
  & Invalid state / abort
  & Confirmed \\

4 & HarfBuzz & hb-ot-layout-gsubgpos.hh:109 & \texttt{is\_lookup\_done} & Null pointer dereference
  & Confirmed \\

5 & HarfBuzz & hb-ot-layout.cc:979 
  & \texttt{hb\_ot\_layout\_language\_get\_feature\_tags}
  & Null pointer dereference
  & Confirmed \\

6 & libopus & opus\_encoder.c:845 & \texttt{frame\_size\_select}
  & Stack overflow
  & Confirmed \\

7 & zlib & inflate.c:1205 & \texttt{inflateSetDictionary}
  & Null pointer dereference
  & Confirmed \\

8 & OpenSSL & evp\_enc.c:1221 & \texttt{EVP\_CIPHER\_CTX\_gettable\_params}
  & Null pointer dereference
  & Confirmed \\

9 & OpenSSL & p\_lib.c:131 & \texttt{EVP\_PKEY\_copy\_parameters}
  & Null pointer dereference
  & Confirmed \\

10 & libssh & connector.c:751 & \texttt{ssh\_event\_add\_connector}
   & Invalid state / null pointer dereference & Pending \\
\bottomrule
\end{tabular}%
}
\end{table*}

\subsubsection{Library Bug Discovery}
\label{sec:bugs}
Hopper++ discovered 10 new bugs across five libraries, all of which we reported to the corresponding upstream communities. We distinguish reported bugs from those confirmed by library developers: at the time of writing, 9 have been confirmed and the remaining one, in libssh, is still under review. Of the nine confirmed bugs, five are in HarfBuzz, two in OpenSSL, one in Opus, and one in zlib. \autoref{tab:library-bugs} lists all ten reports with their status.

To identify these bugs, we manually launch Hopper++'s crash validation module after each fuzzing campaign and provide it with all raw crashes generated during the run. The module automatically translates the crashing DSL programs into C reproducers, deduplicates crash reports, and analyzes the remaining cases to distinguish potential library bugs from other failures. We then manually investigate the cases classified as library-bug candidates. For each candidate, we attempt to reproduce the crash on the latest version of the library, inspect the stack backtrace to identify its root cause, propose a possible fix, and submit a report to the upstream developers for confirmation and remediation. \autoref{sec:validation} evaluates the filtering effect of this module.

The confirmed cases cover different failure modes. The HarfBuzz reports include null-pointer dereferences and inconsistent buffer states after unsuccessful deserialization. The OpenSSL cases involve null pointers reached through cipher-context and key-parameter operations. The Opus case exposes a stack overflow following invalid frame-size selection, while the zlib case concerns a missing null-dictionary check. The libssh report concerns a connector event being overwritten after a failed operation. Because its upstream review remains pending, we do not include it in the accepted count. These examples show that the generated API sequences exposed defects across several library domains and failure modes.

\subsection{Analysis of Key Mechanisms}
\label{sec:mechanisms}
We next examine the effectiveness of the three mechanisms of Hopper++. \autoref{sec:llm-dsl} analyzes the branches covered by LLM-generated DSL inputs during fuzzing, \autoref{sec:static infer} evaluates the correctness of statically inferred constraints, and \autoref{sec:validation} measures how much crash validation reduces the reports requiring manual review. 

\subsubsection{Coverage from LLM-Generated DSL Programs}
\label{sec:llm-dsl}

\begin{figure}[!t]
    \centering
    \includegraphics[width=\columnwidth]
        {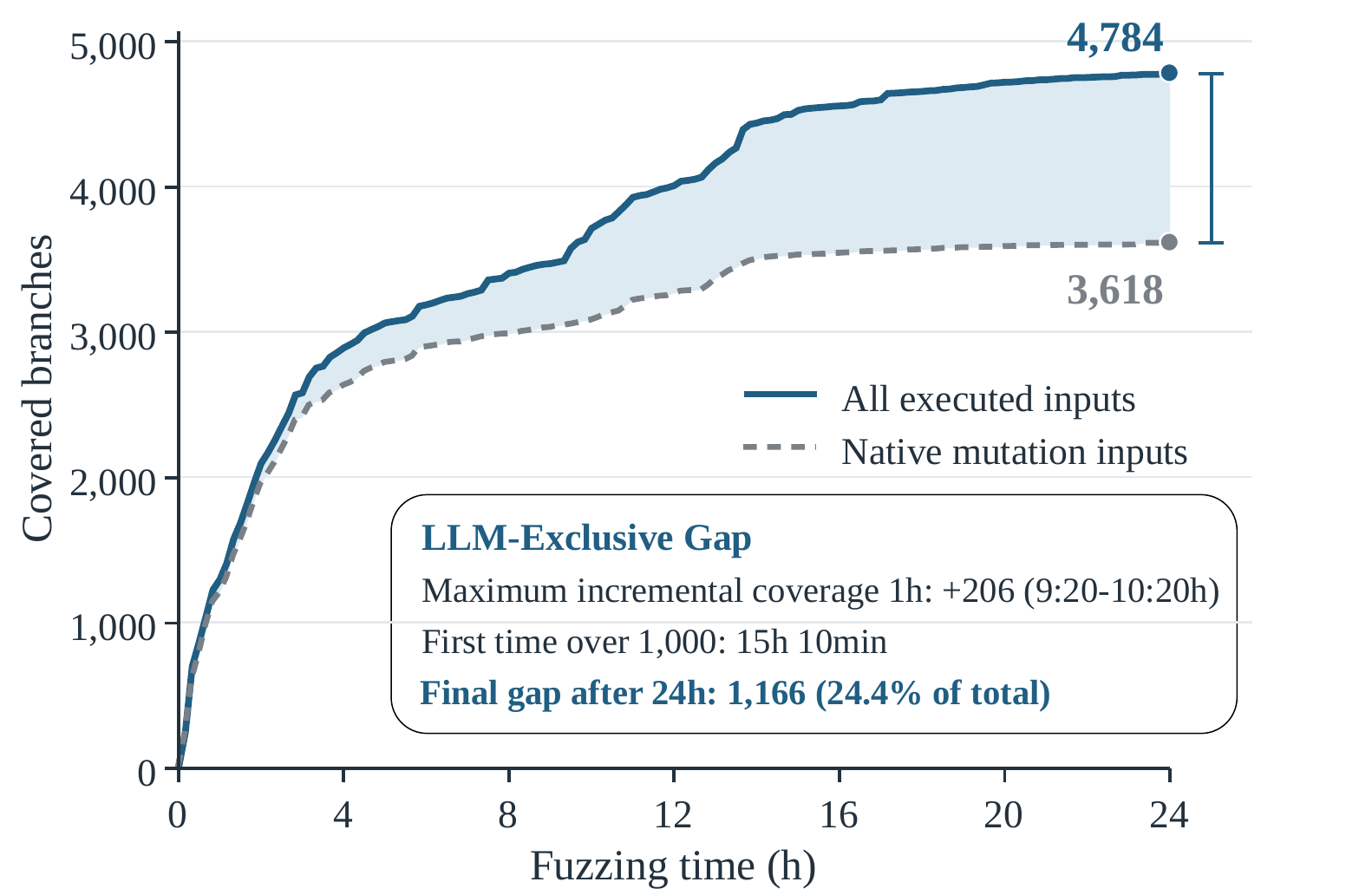}
    \caption{Mean cumulative LLVM branch coverage over 24 hours. The shaded gap shows LLM-exclusive coverage at each time point.}
    \label{fig:llm-dsl-coverage-time}
\end{figure}

To determine which branches are reached by LLM-generated DSL inputs, \autoref{fig:llm-dsl-coverage-time} the cumulative coverage of two input sources within the same Hopper++ runs. The upper curve counts branches covered by all executed inputs, while the lower curve counts branches covered by native-mutation inputs. The gap therefore measures the branches reached only by LLM-generated programs throughout the run. This gap gradually widens over the 24-hour period. At the end of the runs, all inputs cover an average of 4783.73 branches, compared with 3618.10 branches covered by native-mutation inputs, leaving an average of 1165.63 LLM-exclusive branches.

\begin{figure}[!t]
    \raggedright
    \includegraphics[width=\columnwidth]
        {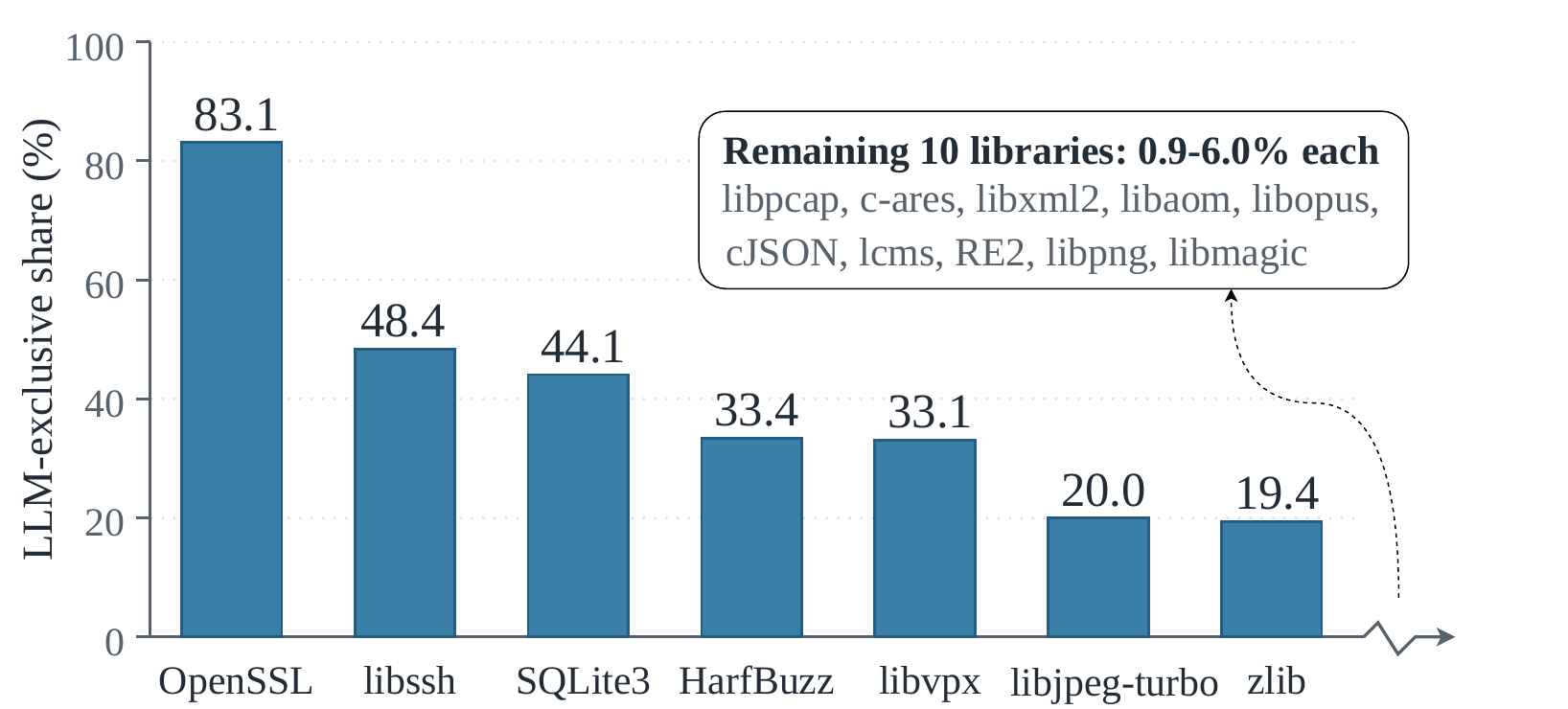}
    \caption{Mean cumulative LLVM branch coverage over 24 hours. The shaded gap shows branches reached only by LLM-generated DSL inputs.}
    \label{fig:llm-dsl-coverage-library}
\end{figure}

\autoref{fig:llm-dsl-coverage-library} shows where LLM-exclusive coverage is most pronounced. LLM-exclusive branches account for 83.05\% of the final covered branches in OpenSSL, 48.42\% in libssh, 44.10\% in SQLite3, and 33.40\% in HarfBuzz. These libraries offer rich APIs with structured arguments or multi-step interactions, for which LLM-generated DSL programs may reach valid usage patterns that native mutation explores less readily. The share is also substantial in libvpx (33.1\%), libjpeg-turbo (20.0\%), and zlib (19.4\%), while in the remaining ten libraries it is at most 6\%. One possible explanation is that once valid inputs are available, native mutation may cover many of the same branches, leaving a smaller exclusive share for LLM-generated inputs.

\subsubsection{Quality of Statically Inferred Constraints}
\label{sec:static infer}
This analysis asks how accurately Hopper++ infers initial API constraints from library headers. We manually reviewed the constraints produced by static inference to assess their correctness and characterize recurring errors. Across the recorded runs, Hopper++ inferred 2777 constraint instances before pilot-phase validation, of which 2455 were correct, yielding an instance-level accuracy of 88.40\%. After deduplicating constraints across runs, 1999 of 2287 distinct constraints were correct, yielding a distinct-constraint accuracy of 87.41\%. Accuracy measures whether the inferred constraints are correct, not how much they contribute to coverage. These data also do not evaluate online constraint inference or constraint reconciliation.

The errors were concentrated in two overly restrictive patterns. Of the 288 distinct incorrect constraints, 123 (42.71\%) incorrectly required a nullable argument to be non-NULL, while 51 (17.71\%) incorrectly required initialization of an output parameter. Together, these patterns account for 60.42\% of the distinct errors. They suggest a conservative tendency in the model’s interpretation of pointer arguments: it may assume that a pointer must be non-NULL or initialized even when the API permits NULL or writes to the parameter itself.

We expect incorrect NonNull constraints to have limited impact on bug detection: they prevent NULL inputs rather than introduce invalid calls that could generate spurious crash reports. In our review, 97 of the 123 false NonNull constraints (78.86\%) concerned NULL-safe cleanup, optional outputs, or simple queries, where the excluded behavior is unlikely to expose a library bug. We therefore report a supplementary accuracy measure excluding these 123 errors: 1999 of the remaining 2164 distinct constraints are correct (92.38\%). This measure reflects the accuracy of the remaining constraint set, not a reclassification of false NonNull constraints as correct. The other 26 false NonNull constraints can still exclude meaningful behavior, such as default context selection or callback clearing, and may reduce coverage.

\begin{table}[t]
\centering
\caption{Accuracy of statically inferred constraints.}
\label{tab:static-constraint-accuracy}
\begin{threeparttable}
\setlength{\tabcolsep}{3pt}
\resizebox{\columnwidth}{!}{%
\begin{tabular}{lrrrrrrrr}
\toprule
Library & Func. & Args. & Inferred & Correct &
Accuracy (\%) & Err. NN & Err. NI & Other \\
\midrule
c-ares         &  42 &  47 &  54 &  51 & \textbf{94.44}  &  0 &  2 &  1 \\
cJSON          &  18 &  26 &  26 &  13 & \textbf{50.00}  &  3 &  0 & 10 \\
HarfBuzz       & 101 & 135 & 141 & 125 & \textbf{88.65}  &  5 &  7 &  4 \\
lcms           & 156 & 210 & 220 & 199 & \textbf{90.45}  & 15 &  4 &  2 \\
libaom         &  10 &  12 &  12 &   8 & \textbf{66.67}  &  4 &  0 &  0 \\
libjpeg-turbo  &   9 &  12 &  12 &  11 & \textbf{91.67}  &  0 &  0 &  1 \\
libmagic       &   0 &   0 &   0 &   0 & --             &  0 &  0 &  0 \\
libopus        &  24 &  32 &  32 &  26 & \textbf{81.25}  &  2 &  0 &  4 \\
libpcap        &  52 &  68 &  85 &  72 & \textbf{84.71}  &  2 &  3 &  8 \\
libpng         & 115 & 252 & 259 & 204 & \textbf{78.76}  & 42 &  7 &  6 \\
libssh         & 121 & 141 & 142 & 132 & \textbf{92.96}  &  6 &  2 &  2 \\
libvpx         &   2 &   2 &   2 &   2 & \textbf{100.00} &  0 &  0 &  0 \\
libxml2        & 128 & 180 & 187 & 157 & \textbf{83.96}  & 16 &  0 & 14 \\
OpenSSL        & 538 & 725 & 739 & 696 & \textbf{94.18}  & 18 &  5 & 20 \\
RE2            &  24 &  27 &  27 &  24 & \textbf{88.89}  &  0 &  3 &  0 \\
SQLite3        & 137 & 180 & 215 & 168 & \textbf{78.14}  &  8 & 15 & 24 \\
zlib           &  69 & 116 & 134 & 111 & \textbf{82.84}  &  2 &  3 & 18 \\
\midrule
\textbf{Total} & \textbf{1,546} & \textbf{2,165} &
\textbf{2,287} & \textbf{1,999} & \textbf{87.41} &
\textbf{123} & \textbf{51} & \textbf{114} \\
\bottomrule
\end{tabular}%
}
\begin{tablenotes}[flushleft]
\footnotesize
\item Func.: functions with an inferred constraint;
\item Args.: distinct
function--argument positions with an inferred constraint.
\item Err. NN / NI / Other: incorrect NonNull, NeedInit, and remaining types. 
\item Accuracy is undefined for libmagic because number is zero.
\end{tablenotes}
\end{threeparttable}
\end{table}

\subsubsection{Crash Triage Effectiveness}
\label{sec:validation}
This experiment asks how much crash validation reduces the number of reports requiring manual inspection, and whether the instances judged valid by manual review remain among its candidates. Our counting unit is a crash instance: a crash report recorded in one run. Counts aggregate five runs per library, so the same underlying issue may appear more than once. As \autoref{tab:crash-validation} shows, across five runs per library, Hopper++ produced 2663 raw crashes, of which 43 were judged by manual review to expose valid library issues in the tested versions. We define the false-positive rate (FPR) as the proportion of crash reports that do not meet this review criterion. The pooled raw FPR was 98.39\%, illustrating the substantial effort required to inspect every crash.

Hopper++'s crash validation module classified 128 crashes as candidate library bugs, reducing the number of crashes requiring manual review by 2535 (95.19\%). All 43 manually validated crash instances remained in this set, while the number of false positives fell from 2620 to 85. Consequently, the pooled FPR among candidate crashes selected for review decreased to 66.41\%, a reduction of 31.98 percentage points. The proportion of reviewed crashes that met our criterion rose from 1.61\% to 33.59\% after they went through the validation module. The principal benefit of crash validation is therefore a substantial reduction in the number of reports requiring inspection, with no loss of the valid instances observed in this evaluation. 

The 43 manually validated crash instances correspond to 29 distinct underlying issues after excluding 14 duplicate instances. Of these distinct issues, 3 originated in wrapper code, including cre2 rather than RE2, and were excluded from our target-library bug submissions. Among the remaining issues, 2 had already been reported by others and were excluded from our new bug reports. For 4 other issues, maintainers had previously rejected reports of the same or similar behavior. In 2 cases, maintainers considered the triggering call paths unreasonable, although the documentation did not prohibit them. We excluded 6 issues because newer library versions had already changed the relevant code. We also chose not to submit 2 of the remaining issues because we assessed their defensive-coding weaknesses as low impact. Both involved assertions used in place of conditional guards. We submitted the remaining 10 distinct target-library issues, as detailed in \autoref{sec:bugs}.

\begin{table}[t]
\centering
\caption{Crash review results aggregated over five runs per library. ``Manually validated'' counts crash instances judged to expose valid library issues, not upstream-confirmed bugs.}
\label{tab:crash-validation}
\setlength{\tabcolsep}{3pt}
\renewcommand{\arraystretch}{1.1}

\resizebox{\columnwidth}{!}{%
\begin{tabular}{@{}l*{9}{r}@{}}
\toprule
 & {\scriptsize c-ares}
 & {\scriptsize cJSON}
 & {\scriptsize HarfBuzz}
 & {\scriptsize lcms}
 & {\scriptsize libaom}
 & {\scriptsize libjpeg-turbo}
 & {\scriptsize libmagic}
 & {\scriptsize libopus}
 & {\scriptsize libpcap} \\
\midrule
Raw crashes        & 196 & 220 & 356 & 238 & 18 & 376 & 31 & 237 & 116 \\
Candidates         & 5   & 3   & 30  & 12  & 0  & 16  & 0  & 15  & 3   \\
Manually validated & 0   & 0   & 14  & 3   & 0  & 0   & 0  & 8   & 0   \\
\bottomrule
\end{tabular}%
}

\vspace{4pt}
\resizebox{\columnwidth}{!}{%
\begin{tabular}{@{}l*{9}{r}@{}}
\toprule
 & {\scriptsize libpng}
 & {\scriptsize libssh}
 & {\scriptsize libvpx}
 & {\scriptsize libxml2}
 & {\scriptsize OpenSSL}
 & {\scriptsize RE2}
 & {\scriptsize SQLite3}
 & {\scriptsize zlib}
 & {\scriptsize\bfseries Total} \\
\midrule
Raw crashes        & 146 & 120 & 4 & 191 & 83 & 84 & 115 & 132 & \textbf{2,663} \\
Candidates         & 11  & 9   & 0 & 1   & 11 & 6  & 2   & 4   & \textbf{128}   \\
Manually validated & 0   & 2   & 0 & 0   & 8  & 5  & 0   & 3   & \textbf{43}    \\
\bottomrule
\end{tabular}%
}

\vspace{5pt}
{\footnotesize
\textbf{Reports requiring review:}
2,663 $\rightarrow$ 128;
\textbf{2,535 fewer (95.19\%)}.\par
\textbf{Pooled FPR:}
98.39\% $\rightarrow$ 66.41\%;
\textbf{31.98 percentage points lower}.\par}
\end{table}
\section{Discussions}

\subsection{Over-Constraining Valid API Behavior}
Hopper++ uses LLM-inferred constraints to help the fuzzer construct valid API calls, but an incorrect constraint may exclude behavior that the library actually permits. In our analysis, the most common errors were overly restrictive \texttt{NonNull} constraints and incorrect initialization requirements for output parameters. Such constraints may prevent the fuzzer from exercising optional arguments, size-query patterns, or other valid boundary cases. These errors can shrink the effective search space, reduce coverage of valid API behaviors, and potentially cause the fuzzer to miss bugs that are only exposed under such boundary conditions. This suggests that future improvements should focus on identifying and mitigating constraints that have a inappropriate impacts on exploration.

\subsection{Closing Feedback Loop Across Modules}
A potential next step is to connect the currently separate sources of feedback into a self-correcting constraint system. Execution outcomes could provide evidence for revising constraints that repeatedly cause generation or execution failures, while manually verified crash analysis could reveal missing API preconditions or valid boundary behaviors. Each inferred constraint would retain its source and confidence, and proposed revisions would be tested before affecting the fuzzing campaign.

\subsection{Allocation of LLM Effort}
Our evaluation shows that LLM-generated DSL programs contribute very different amounts of exclusive coverage across libraries. Future work could adjust generation frequency and target selection according to recent coverage gains, API-level progress, and inference cost. This would devote more requests to APIs where semantic generation continues to help, while reducing requests when their marginal benefit falls.

\section{Related Work}

\subsection{API Fuzzing}
Library fuzzing requires programs that satisfy dependencies between API calls, including object initialization, argument relationships, and resource lifecycles. Automated driver generation reduces the effort of encoding these requirements manually. FuzzGen derives API interactions from existing consumer code~\cite{ispoglou2020fuzzgen}, while APICraft combines information from library headers, binaries, and execution traces to extract dependencies for driver construction~\cite{zhang2021apicraft}. GraphFuzz represents API relationships with a graph-based intermediate representation to support structure-aware mutation~\cite{green2022graphfuzz}.

Hopper generates and mutates DSL programs, executes them through an interpreter, and infers API constraints from runtime feedback~\cite{hopper2023}. Hopper++ adds semantic guidance to this framework. Coverage-increasing LLM-generated programs enter the corpus for further mutation, while constraints inferred from headers and unresolved runtime failures are reconciled with stored constraints before guiding subsequent tests.

\subsection{LLM-Guided Test Generation}
LLMs support both test generation and iterative exploration. CodaMosa invokes an LLM when search-based test generation reaches a coverage plateau~\cite{codamosa2023}. TitanFuzz generates and mutates programs for deep-learning libraries, while FuzzGPT uses historical bug-triggering programs to encourage unusual tests~\cite{titanfuzz2023,fuzzgpt2024}. Fuzz4All provides a general LLM-based generation and mutation loop~\cite{fuzz4all2024}, and ChatAFL uses LLM-derived protocol knowledge for message generation and state exploration~\cite{chatafl2024}.

For library fuzzing, PromptFuzz uses coverage feedback for LLM-based driver generation~\cite{promptfuzz}. The Scheduzz preprint explores API combination constraints and scheduling of API groups and drivers~\cite{scheduzz2025}. ELFuzz uses coverage-guided evolution to synthesize input generators~\cite{elfuzz2025}. Hopper++ integrates LLM guidance with interpretative library fuzzing. Coverage gains select useful DSL examples. Given an example, target selection uses per-API coverage, parameter-type dependencies, and exploration history to guide further generation. Generated programs enter Hopper's ongoing execution and mutation loop.

\subsection{Semantic Constraints and Crash Validation}
Semantic guidance also supports input dependencies and valid operation sequences. Skyfire learns syntax and semantics from a corpus for structured-input generation~\cite{wang2017skyfire}, while RESTler infers request dependencies for stateful REST API testing~\cite{atlidakis2019restler}. APICraft and Hopper address dependencies in native library APIs~\cite{zhang2021apicraft,hopper2023}. Hopper++ additionally infers constraints from headers, analyzes runtime failures unresolved by existing rules, and reconciles proposed constraints with stored requirements.

Invalid API usage can also make generated tests produce crashes that resemble library defects. Work on Google's OSS-Fuzz-Gen combines constraint-guided driver generation with context-aware crash validation to reduce false positives~\cite{lessons2026}. Hopper++ validates crashes after DSL-based exploration by translating programs into C reproducers, deduplicating reports, and combining reproduction evidence with argument provenance, constraint signals, and API documentation. It selects candidates for manual investigation and upstream confirmation. Such screening does not establish functional correctness. Non-crashing logical errors require an appropriate oracle, as illustrated by Csmith's differential compiler testing~\cite{yang2011finding}.

\section{Conclusion}

Hopper++ combines continuous LLM guidance with Hopper's interpretative, coverage-guided exploration for hybrid library fuzzing. Execution feedback connects semantic program generation with continued mutation. Constraint inference supports valid API usage, and crash validation selects candidates for manual investigation. Across 17 libraries in 24-hour campaigns, Hopper++ achieved higher branch coverage than Hopper on 16, with a median relative gain of 81.59\%. We reported 10 new bugs found by Hopper++, nine of which have been confirmed by upstream developers.

%\section*{Open Science}
%We release the source code of \tool, the evaluation scripts, and the evaluation data at \url{xxxx}.

% Keep identifying acknowledgments out of the anonymous submission.
%\input{tex/10_acknowledgment}
% If applicable, add an "AI Tool Usage" section here as specified by DSN.
% Appendices count toward the 11-page limit. Enable once content is present.
%\input{tex/9_appendix.tex}

% Flush floats before the bibliography heading so reference-only pages are
% separate from all content that counts toward the 11-page limit.
\clearpage
\printbibliography

@online{llvm-cov,
 title = {Source-based Code Coverage},
 url = {https://clang.llvm.org/docs/SourceBasedCodeCoverage.html}
}

@inproceedings{babic2019fudge,
  title={Fudge: fuzz driver generation at scale},
  author={Babi{\'c}, Domagoj and Bucur, Stefan and Chen, Yaohui and Ivan{\v{c}}i{\'c}, Franjo and King, Tim and Kusano, Markus and Lemieux, Caroline and Szekeres, L{\'a}szl{\'o} and Wang, Wei},
  booktitle={Proceedings of the 2019 27th ACM Joint Meeting on European Software Engineering Conference and Symposium on the Foundations of Software Engineering},
  pages={975--985},
  year={2019}
}

@inproceedings{ispoglou2020fuzzgen,
  ids={fuzzgen2020},
  title={{FuzzGen}: Automatic Fuzzer Generation},
  author={Ispoglou, Kyriakos K. and Austin, Daniel and Mohan, Vishwath and Payer, Mathias},
  booktitle={29th USENIX Security Symposium (USENIX Security 20)},
  pages={2271--2287},
  year={2020},
  url={https://www.usenix.org/conference/usenixsecurity20/presentation/ispoglou}
}

@inproceedings{zhang2021apicraft,
  title={{APICraft}: Fuzz Driver Generation for Closed-source {SDK} Libraries},
  author={Zhang, Cen and Lin, Xingwei and Li, Yuekang and Xue, Yinxing and Xie, Jundong and Chen, Hongxu and Ying, Xinlei and Wang, Jiashui and Liu, Yang},
  booktitle={30th USENIX Security Symposium (USENIX Security 21)},
  pages={2811--2828},
  year={2021}
}

@inproceedings{green2022graphfuzz,
  ids={graphfuzz2022},
  author={Green, Harrison and Avgerinos, Thanassis},
  booktitle={2022 IEEE/ACM 44th International Conference on Software Engineering (ICSE)}, 
  title={{GraphFuzz}: Library {API} Fuzzing with Lifetime-aware Dataflow Graphs}, 
  year={2022},
  pages={1070--1081},
  doi={10.1145/3510003.3510228},
}

@inproceedings{promptfuzz,
  author = {Lyu, Yunlong and Xie, Yuxuan and Chen, Peng and Chen, Hao},
  title = {Prompt Fuzzing for Fuzz Driver Generation},
  year = {2024},
  isbn = {9798400706363},
  publisher = {Association for Computing Machinery},
  address = {New York, NY, USA},
  url = {https://doi.org/10.1145/3658644.3670396},
  doi = {10.1145/3658644.3670396},
  booktitle = {Proceedings of the 2024 ACM SIGSAC Conference on Computer and Communications Security},
  pages = {3793--3807},
  numpages = {15},
  location = {Salt Lake City, UT, USA},
  series = {CCS '24},
}

@inproceedings{hopper2023,
  author = {Chen, Peng and Xie, Yuxuan and Lyu, Yunlong and Wang, Yuxiao and Chen, Hao},
  title = {{Hopper}: Interpretative Fuzzing for Libraries},
  booktitle = {Proceedings of the 2023 ACM SIGSAC Conference on Computer and Communications Security},
  year = {2023},
  pages = {1600--1614},
  doi = {10.1145/3576915.3616610},
}

@online{cjson,
  author = {Gamble, Dave},
  title = {{cJSON}: Ultralightweight {JSON} Parser in {ANSI C}},
  url = {https://github.com/DaveGamble/cJSON},
  urldate = {2026-12-02},
}

@inproceedings{yang2011finding,
  title={Finding and understanding bugs in C compilers},
  author={Yang, Xuejun and Chen, Yang and Eide, Eric and Regehr, John},
  booktitle={Proceedings of the 32nd ACM SIGPLAN conference on Programming language design and implementation},
  pages={283--294},
  year={2011}
}

@inproceedings{atlidakis2019restler,
  title={Restler: Stateful {REST} {API} fuzzing},
  author={Atlidakis, Vaggelis and Godefroid, Patrice and Polishchuk, Marina},
  booktitle={2019 IEEE/ACM 41st International Conference on Software Engineering (ICSE)},
  pages={748--758},
  year={2019},
  organization={IEEE}
}

@inproceedings{wang2017skyfire,
  title={Skyfire: Data-driven seed generation for fuzzing},
  author={Wang, Junjie and Chen, Bihuan and Wei, Lei and Liu, Yang},
  booktitle={2017 IEEE Symposium on Security and Privacy (SP)},
  pages={579--594},
  year={2017},
  organization={IEEE}
}

@misc{ossfuzz,
  author       = {{Google}},
  title        = {{OSS-Fuzz}: Continuous Fuzzing for Open Source Software},
  howpublished = {\url{https://github.com/google/oss-fuzz}},
  year         = {2025},
  note         = {Accessed: 2025-05}
}

@misc{libpng,
  author       = {{PNG Development Group}},
  title        = {{libpng}: The Official {PNG} Reference Library},
  howpublished = {\url{https://www.libpng.org/pub/png/libpng.html}},
  year         = {2026},
  note         = {Accessed: 2026-11}
}

@misc{zlib,
  author       = {Gailly, Jean-loup and Adler, Mark},
  title        = {{zlib}: A Massively Spiffy Yet Delicately Unobtrusive Compression Library},
  howpublished = {\url{https://zlib.net/}},
  year         = {2026},
  note         = {Accessed: 2026-11}
}

@misc{sqlite3,
  author       = {{SQLite Consortium}},
  title        = {{SQLite}: Small. Fast. Reliable. Choose any three.},
  howpublished = {\url{https://www.sqlite.org/}},
  year         = {2026},
  note         = {Accessed: 2026-11}
}

@misc{zlib_manual,
  author       = {Jean-loup Gailly and Mark Adler},
  title        = {{zlib} Manual},
  year         = {2026},
  howpublished = {\url{https://zlib.net/manual.html}},
  note         = {Accessed: 2026-11-30}
}

@misc{treesitter,
  author       = {Brunsfeld, Max and {Tree-sitter Contributors}},
  title        = {{Tree-sitter}: An Incremental Parsing System for Programming Tools},
  howpublished = {\url{https://github.com/tree-sitter/tree-sitter}},
  year         = {2026},
  note         = {Accessed: 2026-12}
}

@inproceedings{codamosa2023,
  author = {Lemieux, Caroline and Inala, Jeevana Priya and Lahiri, Shuvendu K. and Sen, Siddhartha},
  title = {{CodaMosa}: Escaping Coverage Plateaus in Test Generation with Pre-trained Large Language Models},
  booktitle = {2023 IEEE/ACM 45th International Conference on Software Engineering (ICSE)},
  year = {2023},
  pages = {919--931},
  doi = {10.1109/icse48619.2023.00085},
}

@inproceedings{titanfuzz2023,
  author = {Deng, Yinlin and Xia, Chunqiu Steven and Peng, Haoran and Yang, Chenyuan and Zhang, Lingming},
  title = {Large Language Models Are Zero-Shot Fuzzers: Fuzzing Deep-Learning Libraries via Large Language Models},
  booktitle = {Proceedings of the 32nd ACM SIGSOFT International Symposium on Software Testing and Analysis},
  year = {2023},
  pages = {423--435},
  doi = {10.1145/3597926.3598067},
}

@inproceedings{fuzzgpt2024,
  author = {Deng, Yinlin and Xia, Chunqiu Steven and Yang, Chenyuan and Zhang, Shizhuo Dylan and Yang, Shujing and Zhang, Lingming},
  title = {Large Language Models are Edge-Case Generators: Crafting Unusual Programs for Fuzzing Deep Learning Libraries},
  booktitle = {Proceedings of the IEEE/ACM 46th International Conference on Software Engineering},
  year = {2024},
  pages = {1--13},
  doi = {10.1145/3597503.3623343},
}

@inproceedings{fuzz4all2024,
  author = {Xia, Chunqiu Steven and Paltenghi, Matteo and Le Tian, Jia and Pradel, Michael and Zhang, Lingming},
  title = {{Fuzz4All}: Universal Fuzzing with Large Language Models},
  booktitle = {Proceedings of the IEEE/ACM 46th International Conference on Software Engineering},
  year = {2024},
  pages = {1--13},
  doi = {10.1145/3597503.3639121},
}

@inproceedings{lessons2026,
  author = {Amusuo, Paschal and Liu, Dongge and Mendez, Ricardo Andres Calvo and Metzman, Jonathan and Chang, Oliver and Davis, James C},
  title = {Lessons from Mitigating False Positives in Google's {OSS-Fuzz-Gen}},
  booktitle = {Proceedings of the 34th ACM International Conference on the Foundations of Software Engineering},
  year = {2026},
  pages = {316--321},
  doi = {10.1145/3803437.3805205},
}

@inproceedings{chatafl2024,
  author = {Meng, Ruijie and Mirchev, Martin and Böhme, Marcel and Roychoudhury, Abhik},
  title = {Large Language Model Guided Protocol Fuzzing},
  booktitle = {Network and Distributed System Security Symposium (NDSS)},
  year = {2024},
  doi = {10.14722/ndss.2024.24556},
  url = {https://www.ndss-symposium.org/ndss-paper/large-language-model-guided-protocol-fuzzing/},
}

@misc{scheduzz2025,
  author = {Li, Yan and Yang, Wenzhang and Wang, Yuekun and Gao, Jian and Wang, Shaohua and Xue, Yinxing and Zhang, Lijun},
  title = {{Scheduzz}: Constraint-based Fuzz Driver Generation with Dual Scheduling},
  year = {2025},
  eprint = {2507.18289},
  eprinttype = {arxiv},
  doi = {10.48550/arXiv.2507.18289},
  url = {https://arxiv.org/abs/2507.18289},
}

@inproceedings{elfuzz2025,
  author = {Chen, Chuyang and Dolan-Gavitt, Brendan and Lin, Zhiqiang},
  title = {{ELFuzz}: Efficient Input Generation via {LLM}-driven Synthesis Over Fuzzer Space},
  booktitle = {34th USENIX Security Symposium (USENIX Security 25)},
  year = {2025},
  pages = {6279--6298},
  publisher = {USENIX Association},
  url = {https://www.usenix.org/conference/usenixsecurity25/presentation/chen-chuyang},
}

@inproceedings{asan2012,
  author = {Serebryany, Konstantin and Bruening, Derek and Potapenko, Alexander and Vyukov, Dmitriy},
  title = {{AddressSanitizer}: A Fast Address Sanity Checker},
  booktitle = {2012 USENIX Annual Technical Conference (USENIX ATC 12)},
  year = {2012},
  pages = {309--318},
  publisher = {USENIX Association},
  url = {https://www.usenix.org/conference/atc12/technical-sessions/presentation/serebryany},
}

@online{glm53_2026,
  author = {{Z.ai}},
  title = {{GLM-5.3}: Frontier Coding with Emergent Cyber Capabilities},
  date = {2026-08-14},
  url = {https://z.ai/blog/glm-5.3},
  urldate = {2026-12-02},
}

@online{gdb_backtrace,
  author  = {{Free Software Foundation}},
  title   = {Debugging with {GDB}: Backtraces},
  url     = {https://sourceware.org/gdb/current/onlinedocs/gdb.html/Backtrace.html},
  urldate = {2026-12-03}
}

@misc{oss-fuzz-guide,
    title = {OSS-Fuzz Guide: Setting up a new project},
    howpublished = {\url{https://google.github.io/oss-fuzz/getting-started/new-project-guide/}},
    year = {Accessed 2026}
}

@inproceedings{ccs_25_promefuzz,
  author = {Liu, Yuwei and Deng, Junquan and Jia, Xiangkun and Wang, Yanhao and Wang, Minghua and Huang, Lin and Wei, Tao and Su, Purui},
  title = {PromeFuzz: A Knowledge-Driven Approach to Fuzzing Harness Generation with Large Language Models},
  year = {2025},
  isbn = {9798400715259},
  publisher = {Association for Computing Machinery},
  address = {New York, NY, USA},
  url = {https://doi.org/10.1145/3719027.3765222},
  doi = {10.1145/3719027.3765222},
  booktitle = {Proceedings of the 2025 ACM SIGSAC Conference on Computer and Communications Security},
  pages = {1559–1573},
  numpages = {15},
  location = {Taipei, Taiwan},
  series = {CCS '25}
}
\end{document}